\documentclass[twocolumn,nofloatfix]{aastex701}
\usepackage{amsmath}
\graphicspath{{figures/}}
\shorttitle{Roman’s First Detailed Source Reconstruction}
\shortauthors{Qu et al.}

\newcommand{\target}{DES J0330$-$5228}
\newcommand{\cluster}{ACT-CL J0330.9$-$5228}
\newcommand{\kms}{\ensuremath{\mathrm{km\,s^{-1}}}}
\newcommand{\ha}{H$\alpha$}
\newcommand{\oiii}{[O\,\textsc{iii}] $\lambda5007$}
\newcommand{\asec}[1]{\ensuremath{#1^{\prime\prime}}}

\begin{document}

\title{The First Detailed Source Reconstruction of a Strong Lens with Roman:\\
A Structured Star-Forming System at $z=1.45$ behind \cluster}

\author[orcid=0009-0006-0299-0265]{Huimin Qu}
\affiliation{IPAC, California Institute of Technology, 1200 E. California Blvd., Pasadena, CA 91125, USA}
\email[show]{huimin@ipac.caltech.edu}

\author[orcid=0000-0002-9382-9832]{Andreas Faisst}
\affiliation{IPAC, California Institute of Technology, 1200 E. California Blvd., Pasadena, CA 91125, USA}
\email{afaisst@ipac.caltech.edu}

\author[orcid=0000-0001-7166-6035]{Vihang Mehta}
\affiliation{IPAC, California Institute of Technology, 1200 E. California Blvd., Pasadena, CA 91125, USA}
\email{vmehta@ipac.caltech.edu}

\author[orcid=0000-0002-4462-0709]{Kyle Finner}
\affiliation{IPAC, California Institute of Technology, 1200 E. California Blvd., Pasadena, CA 91125, USA}
\email{kfinner@ipac.caltech.edu}

\author[orcid=0000-0001-7957-6202]{Bangzheng Sun}
\affiliation{IPAC, California Institute of Technology, 1200 E. California Blvd., Pasadena, CA 91125, USA}
\email{bzsun@ipac.caltech.edu}

\author[orcid=0000-0002-6313-6808]{Greg Walth}
\affiliation{IPAC, California Institute of Technology, 1200 E. California Blvd., Pasadena, CA 91125, USA}
\email{gwalth@ipac.caltech.edu}

\author[orcid=0000-0002-7964-6749]{Wuji Wang}
\affiliation{IPAC, California Institute of Technology, 1200 E. California Blvd., Pasadena, CA 91125, USA}
\email{wujiwang@ipac.caltech.edu}


\begin{abstract}
We present a pixelated detailed reconstruction of \target,
a strongly lensed star-forming system at $z=1.4547$,
using five-band imaging from the Nancy Grace Roman
Space Telescope (Roman).
Gravitational magnification by \cluster\ allows us
to probe the source on sub-kiloparsec scales.
Our reconstruction reveals two peaks in the main
complex, an elongated feature to the north, and
a compact star-forming region (D) to the southwest.
We show that two knots in a particularly blue arc west of the brightest cluster galaxy are mirror images of the same part of D.
Our reanalysis of archival VLT/X-shooter spectra
reveals a velocity gradient along the slit, with the \ha\ centroid shifting progressively
blueward toward the pair.
Among the four reconstructed regions, D has the
lowest stellar mass
($\sim2\times10^7\,M_\odot$) and the highest
specific star formation rate, indicative of a young star-forming clump within a larger galaxy or the less massive partner in a minor merger.
This is the first detailed reconstruction of a strongly lensed source observed with Roman, showcasing it potential for such analyses across a much larger sample.
\end{abstract}


\section{Introduction}
\label{sec:intro}
Gravitational magnification can reveal structure in distant star-forming galaxies on scales that would otherwise remain unresolved \citep[e.g.,][]{Wuyts2014,Cava2018}.
The most highly magnified images, however, may trace only a small part of the galaxy.
In the Cosmic Snake, for example, four highly stretched
images reveal individual star-forming knots in part of the galaxy,
while a less magnified counterimage shows the entire system \citep{Cava2018}.
Highly magnified regions can contribute disproportionately to the observed spectrum \citep{Er2013}.
Interpreting the spectrum of a bright arc therefore requires
knowing which parts of the source it samples and how strongly
each is magnified \citep[e.g.,][]{Sharon2012,Wuyts2014}.

Strong-lensing models of galaxy clusters commonly use multiple-image
positions to constrain the projected mass distribution
\citep[see][for a review]{Natarajan2024}.
When the arcs are resolved, differences in the shapes of corresponding
features provide additional constraints on the local lens mapping
\citep{Acebron2024,Bazzanini2026}.
Fitting the surface brightness across entire arcs
is computationally demanding given the complexity
of cluster mass distributions and the number of
image pixels involved \citep{Acebron2024,Eid2026}.
With a pixelated source model, however, the same fit
can constrain both the lens mass distribution and
the source morphology without specifying the number
or shapes of star-forming regions in advance
\citep[e.g.,][]{Warren2003,Suyu2006}.

The Nancy Grace Roman Space Telescope
\citep[Roman,][]{Spergel2015,Akeson2019,Perkins2024}
combines a wide field of view with high-resolution multiband imaging.
Its surveys will reveal large samples of distant galaxies strongly lensed by foreground galaxies, groups, and clusters \citep{Kim2023,Wedig2025}.
For highly magnified sources, multiband
reconstructions could reveal how the sizes and stellar masses of star-forming clumps evolve with redshift and whether these clumps account for a larger fraction of star formation at earlier epochs.

\begin{figure*}[tp]
\centering
\includegraphics[width=.97\textwidth]{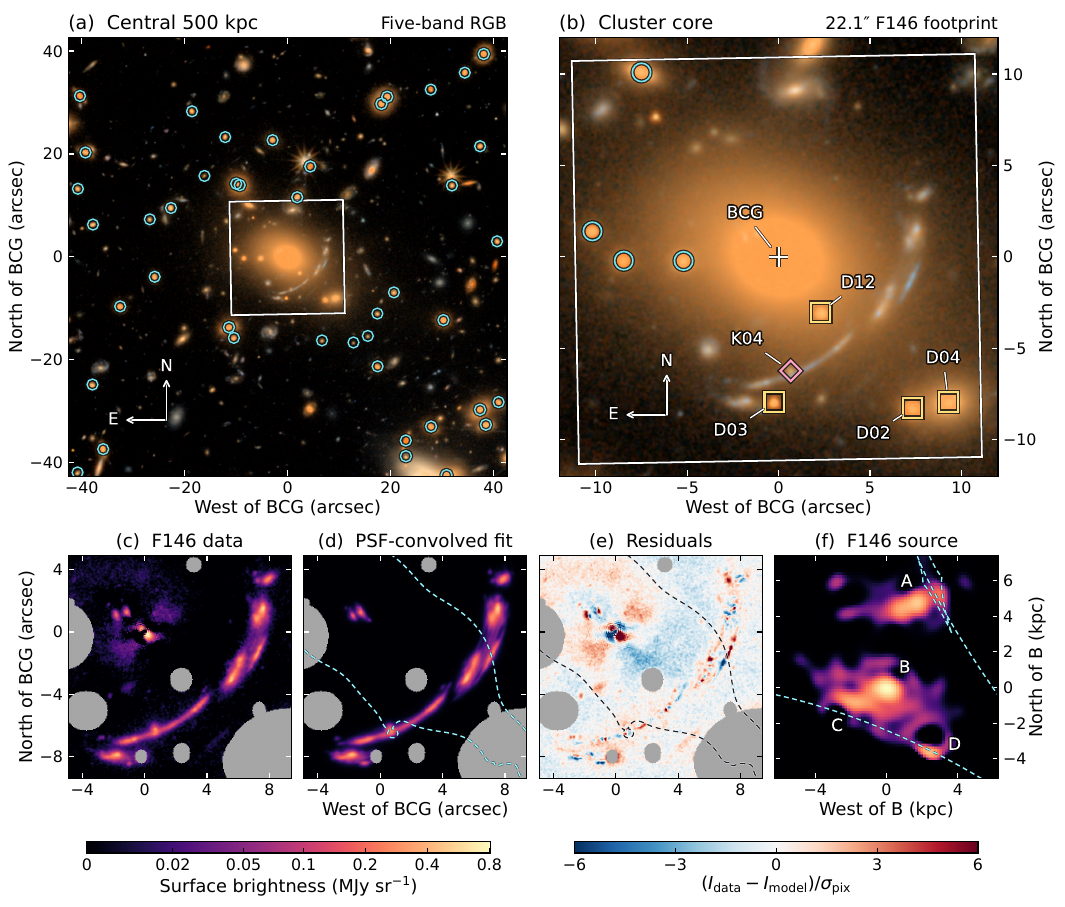}
\caption{(a,b) 
Five-band Roman composites of \cluster, with north up and east to the left.
The white square outlines the F146 cutout used for the fit, \asec{22.1} on a side.
The native mosaic grid is rotated by $1.0^\circ$ relative to the displayed sky coordinates.
We mark galaxies outside the square in (a) and inside it in (b).
Cyan circles mark galaxies that share a luminosity scaling.
We model the brightest cluster galaxy (BCG, white cross) and the four galaxies in yellow squares individually.
K04 (pink diamond) is a candidate perturber.
(c) F146 data after subtraction of the fitted BCG light and local background plane.
(d) PSF-convolved model including light at K04.
(e) Residuals divided by the pixel uncertainties. Gray pixels are masked.
(f) Reconstructed source.
Panels (c,d,f) share a surface brightness scale.
The dashed critical curve in (d,e) maps to the caustic in (f) at $z=1.4547$.}
\label{fig:letter-core}
\end{figure*}

Among Roman's first images\footnote{\url{https://science.nasa.gov/asset/roman/searching-for-dark-matter-in-galaxy-cluster-abell-3128/}.} was a deep view of the
Abell~3128 field.
Behind Abell~3128 lies a second galaxy cluster,
\cluster\ \citep{Werner2007,McCleary2015,Finner2026},
whose brightest cluster galaxy (BCG) is surrounded
by the extended arcs of \target\ \citep{Nord2016}.
Among the arcs west of the BCG, one appears
particularly blue (Figure~\ref{fig:letter-core}b).
What kind of star-forming region gives rise to
this blue arc, and how does it relate to the
rest of the source?
The five Roman bands probe the rest-frame
ultraviolet and optical emission of \target\
($z=1.4547$), allowing us to compare stellar
populations across the reconstructed source.

In this Letter, we undertake the first detailed reconstruction of a strongly lensed source with Roman.
We jointly model the mass
distribution of the cluster core and a pixelated
source using the F146 surface brightness of the arcs.
Holding the inferred lens model fixed, we reconstruct
the source independently in all five bands.
We examine which structures persist across lens
models and reconstruction methods, and compare
stellar masses and recent star formation rates
in matched source-plane apertures.
We then use the reconstructed source morphology
to interpret spatial variations in the nebular
emission across the western arcs observed with
VLT/X-shooter.

This Letter is organized as follows.
Section~\ref{sec:observations} describes the imaging and spectroscopic observations of \target.
In Section~\ref{sec:reconstruction}, we present our lens model and pixelated source reconstruction.
In Section~\ref{sec:resolved}, we interpret the different regions of the reconstructed source and derive their physical properties. We discuss the results and conclude in Section~\ref{sec:discussion}.

We adopt a flat $\Lambda$CDM cosmology consistent
with \citet{Planck2018}, with
$H_0=67.66\,{\rm km\,s^{-1}\,Mpc^{-1}}$
and $\Omega_{\rm m}=0.310$.
Roman colors are given in the AB system
\citep{Oke1974}.
Our fiducial stellar masses and star formation rates assume the initial mass function (IMF) of
\citet{Kroupa2001}.


\section{Observations}
\label{sec:observations}

\subsection{Roman Imaging}

Roman's Wide Field Instrument \citep{Schlieder2024}
observed the field on 2026 October 26--27 in
F062, F106, F146, F158, and F213 as part of
commissioning program~1061.
We extract a cutout \asec{22.1} on a side
(129 proper kpc at the lens) from the publicly
available Level~3 mosaics at MAST, retaining
the native \asec{0.055} pixel grid. 
In each band, we match the background levels
of the four skycells and retain a single pixel
value in regions of overlap.

We use five isolated Gaia DR3 stars
($G=18.6$--$19.9$~mag on the Vega system)
to construct an empirical point-spread function
(PSF) for each of the Roman bands.
After local background subtraction, we align the cutouts around the stars using elliptical Gaussian fits to their cores and normalize them by their aperture fluxes.
We then median-combine the aligned stellar images.
To reduce noise in the faint PSF wings, we derive a radial profile from the median intensity in concentric annuli of the stacked image and smoothly blend it with the two-dimensional core.
The median circularized FWHMs of the fitted
stellar cores are \asec{0.154} (F062),
\asec{0.171} (F106), \asec{0.173} (F146),
\asec{0.181} (F158), and \asec{0.191} (F213).

To isolate the lensed emission, we model the BCG light independently in each band using a multi-Gaussian expansion (MGE).
We mask the arcs and neighboring objects and fit a PSF-convolved sum of eight concentric elliptical Gaussians with nonnegative amplitudes.
Their axis ratios and position angles can vary with scale, allowing for rotations in the isophotes.
We simultaneously fit a local background plane
to account for residual background gradients.
Before lens modeling, we subtract both the fitted
BCG light and the local background from each image
(Figure~\ref{fig:letter-core}c).


\subsection{Spectroscopic Observations}

We adopt the VLT/X-shooter redshifts measured by
\citet{Jullo2026} for the BCG of \cluster\
($z_{\rm l}=0.4404$) and the arc
($z_{\rm s}=1.4547$).
We assume that all source components lie at
$z_{\rm s}=1.4547$, where \asec{1} corresponds to 8.672 proper kpc.

To investigate how the nebular line fluxes and velocities vary across the western arcs, we reanalyze archival VLT/X-shooter near-infrared spectra \citep{Vernet2011,Jullo2026} obtained on
2024 September~1 and 18 (ESO program 113.26QD.001).
Each visit provides 3000~s through
a $\asec{1.20}\times\asec{11}$ slit at position angle $-80^\circ$,
with nominal resolving power 4287 and \asec{0.21} spatial sampling.
We extract the arc spectra from the rectified
two-dimensional ESO archive products and calibrate the fluxes using the corresponding one-dimensional spectra.
We locate the slit using the BCG continuum along the slit and
the telescope offsets across it. We estimate the seeing by fitting the cross-dispersion profile
of the BCG continuum along the slit using the Roman images as templates. The effective seeing FWHM near \ha\ was \asec{1.65} on September~1 and \asec{1.10} on September~18.

On both nights the slit crosses the western arcs but misses the southern image (see Figure~\ref{fig:letter-source}a for
September~18). We extract spectra in two windows, each \asec{0.63} long along the slit, with centers \asec{1.05} apart. The outer window contains the two knots in
the blue arc, K09 and K10 (hereafter the
western pair). The inner window lies near K08, which falls
at the nominal slit edge.
The line measurements are described in Appendix~\ref{sec:line-method}.

\section{Lens Modeling and Source Reconstruction}
\label{sec:reconstruction}

\subsection{Joint Fit to the F146 Image}

We develop a differentiable lens modeling framework
in JAX \citep{Bradbury2018} to jointly constrain
the lens mass distribution and a pixelated source reconstruction
from the F146 surface brightness of the arcs
in the central \asec{22.1} of \cluster.
The likelihood includes no separate constraints
on knot positions or multiple-image associations.
We include Abell~3128 ($z=0.058$) as a separate
foreground lens plane with uniform convergence
and shear.
We fix $\kappa_{\rm fg}=0.032$ and
$\gamma_{\rm fg}=0.027$ based on the barycenter
mass model of \citet{McCleary2015} and the
mass--concentration relation of
\citet{Bhattacharya2013}.
We center an elliptical Navarro--Frenk--White \citep[NFW;][]{NFW1997} halo
 on the BCG light centroid and vary its normalization,
concentration, ellipticity, and orientation. The BCG has a separate
zero-core elliptical dual pseudo-isothermal profile (dPIE) with
free strength, shape, orientation, and truncation radius. Its mass
center can shift relative to the light centroid, with a Gaussian
prior of width \asec{0.22} per coordinate. 
We also fit a residual external shear at the cluster redshift.

We model D02, D03, D04, D12, and K04 with circular dPIE profiles with zero core radii
and independently fitted lensing strengths.
For 119 additional
candidate members from the catalog of \citet{Furtak2026}, we adopt
luminosity-scaled dPIE profiles with a common free normalization.
We place all 124 galaxies, including the BCG, on the cluster plane.
SPHEREx \citep{Bock2026} spectrophotometry of the
unresolved D02--D04 pair yields a redshift of
$z\simeq0.46$, close to the BCG redshift of $z=0.4404$.
D12 lies \asec{0.39} from a spectroscopically confirmed cluster
member \citep{Sifon2016}, but the association is tentative.
K04 lies on the southern arc, \asec{1.93} from D03.
We model its light with a separate Gaussian.
Including an additional mass component at K04
consistently improves the local fit to the
F146 image (Appendix~\ref{sec:geometry}).

\begin{figure*}[tp]
\centering
\includegraphics[width=\textwidth]{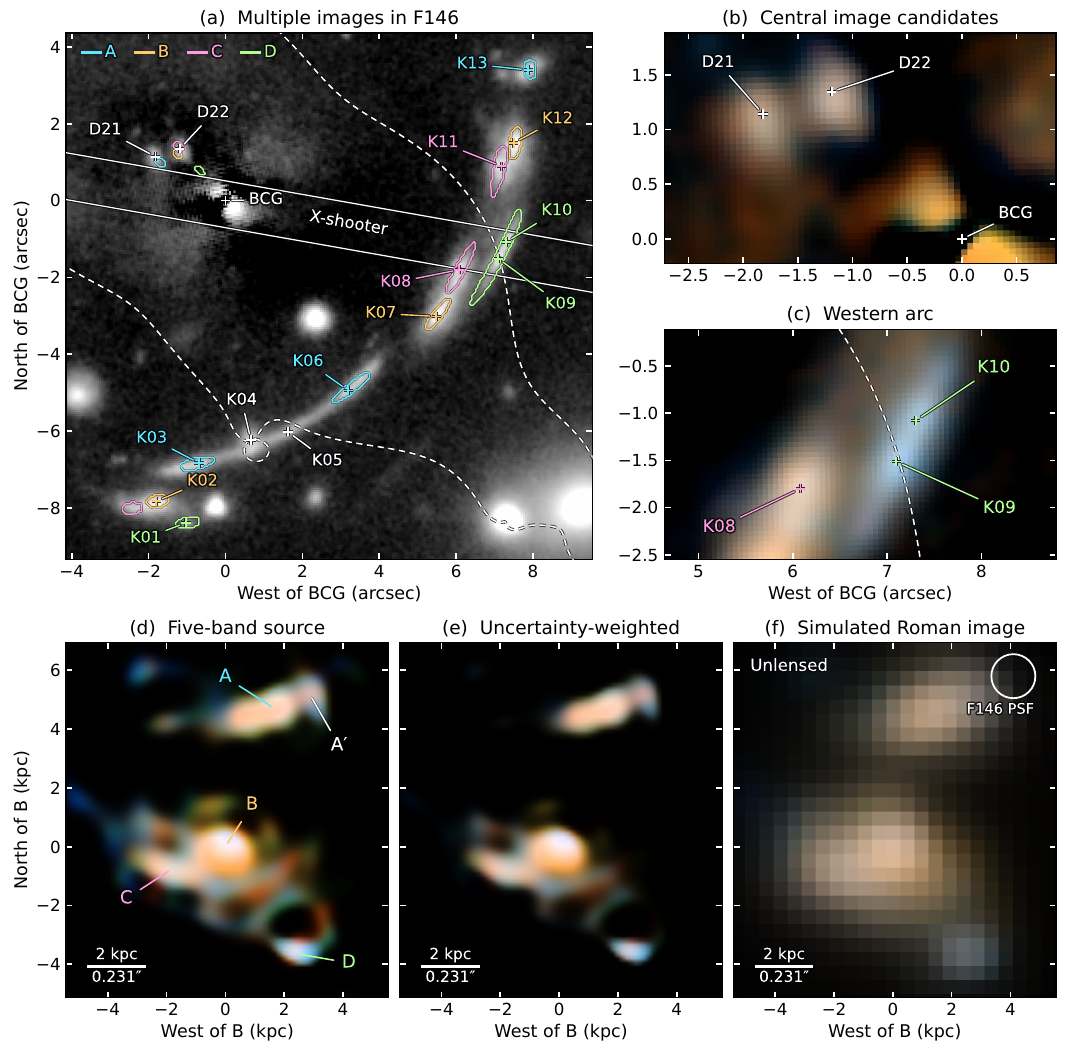}
\caption{(a) Predicted images of the four source apertures (colored outlines) overlaid on the foreground-subtracted F146 data.
We label the 13 knots along the arcs K01--K13.
The green outlines link the western pair K09/K10 and the southern image near K01 to region D. Parallel white lines mark the September~18 X-shooter slit.
The dashed line in (a,c) traces the tangential critical curve.
(b) D21 and D22 near the BCG.
(c) The western arcs.
For panels (b) and (c), we subtract the
foreground light and match all five Roman
bands to a common PSF with a FWHM of
\asec{0.270} before combining them.
(d) Five-band composite of the median
source maps at fixed lens geometry.
(e) The same composite, with a common weight applied to all three
color channels to dim pixels with larger relative uncertainties.
We use the unweighted median maps for photometry.
(f) Simulated Roman view of the unlensed source in (d), sampled on the Roman mosaic grid with the F146 PSF in all five bands (circle, \asec{0.173} FWHM) and no added noise.
In this view, B and C blend together, and
A$^\prime$ is no longer visible as a separate peak.}
\label{fig:letter-source}
\end{figure*}

We then reconstruct the source on a uniform
$140\times140$ grid with a spacing of
\asec{0.0175} (152~pc).
We use a Gaussian random field to favor spatially coherent emission without
prescribing the number or shapes of individual brightness peaks \citep[see also][]{Enzi2026}.
We construct this field by convolving independent
standard normal variables $u$ with a circular
Gaussian kernel $G_\ell$ of dispersion
$\ell=\asec{0.0525}$ (455~pc), normalized to give
the field unit variance under the prior.
A {\em softplus} transformation (smooth, strictly positive mathematical function defined $f(x) = \ln(1+e^x)$) ensures positive
surface brightness at each source pixel $j$,
\begin{equation}
 S_j=5\sigma_{\rm ref}\ln\!\left[1+
 \exp\!\left(2.2\,(G_\ell*u)_j-4\right)\right],
 \label{eq:source}
\end{equation}
where $\sigma_{\rm ref}$ is the median uncertainty of
valid pixels outside the object masks in that band.
The effective source-plane resolution varies
with position and direction
(Appendix~\ref{sec:robustness}).

For a given set of lens mass parameters
$\boldsymbol{\eta}$, we use the two-plane lens
equation \citep[e.g.,][]{McCully2014} to map
each image-plane position $\boldsymbol{\theta}$
to a source-plane position
$\boldsymbol{\beta}(\boldsymbol{\theta};
\boldsymbol{\eta})$.
Since gravitational lensing conserves surface
brightness, the predicted surface brightness
of the arcs before PSF convolution is
\begin{equation}
I_{\rm arc}(\boldsymbol{\theta})
= S\!\left[\boldsymbol{\beta}(\boldsymbol{\theta};
\boldsymbol{\eta})\right],
\label{eq:lensing}
\end{equation}
where $S$ is the surface brightness distribution
of the unlensed source.
We use a single source map to reproduce all
the observed arcs.

We use $4\times4$ supersampling of each image pixel.
At each back-projected subpixel center, we
evaluate $S$ by bilinear interpolation of the
source pixel values $S_j$ in
Equation~\ref{eq:source}.
We average the 16 values, add the light of K04,
and convolve the resulting image with the F146 PSF.
We adopt a Gaussian likelihood with photon and read
noise from the F146 error map, neglecting correlations
between neighboring pixels introduced by drizzling.
The fit includes 121,556 unmasked pixels, of which
9953 lie on the arcs.

We use stochastic variational inference (SVI)
to fit the 19,600 source coefficients jointly
with the lens mass and K04 light parameters.
We approximate the joint posterior by a diagonal Gaussian in the latent variables and maximize the evidence lower bound using reparameterized gradients \citep{KingmaWelling2014} and the
Adam optimizer \citep{KingmaBa2015}.
Among four stable fits with broad local mass priors
and a free mass at K04, we select the fit with the
lowest score combining regional residuals, external
shear, and departures from the mass priors.
We take the center of its variational distribution
as our fiducial lens (Appendix~\ref{sec:geometry}).

\subsection{Multiband Source Reconstruction}

Gravitational lensing is achromatic, but the
distribution of stellar populations and dust
can produce substantial variations in source
morphology with wavelength
\citep[see also][]{Qu2026}.
We therefore hold the lens mass model inferred
from F146 fixed and reconstruct the source
independently in all five Roman bands.
In each band, we convolve the predicted lensed
image with the corresponding empirical PSF
before comparing it with the observations
\citep[e.g.,][]{Warren2003}.
This approach allows us to use each image at
its native angular resolution without first
matching the PSFs across bands.
Each fit starts from a uniform source and allows
the amplitude and width of the Gaussian light
profile of K04 to vary.

Our F146 model reproduces the overall curvature
of the southern and western arcs and much of
the variation in surface brightness along them
(Figure~\ref{fig:letter-core}c--f).
The five-band reconstruction reveals spatial
variations in color across the source and allows
us to trace the blue arc and its redder neighbor
back to distinct regions of the source
(Figure~\ref{fig:letter-source}a,c--e).

\section{A Close-up View of a Star-forming System at \texorpdfstring{$z=1.45$}{z=1.45}}
\label{sec:resolved}

\subsection{Source Morphology and Differential Magnification}
\label{sec:magnification}

We identify four regions in the fiducial F146
source reconstruction (Figure~\ref{fig:letter-source}).
An elongated region (A) lies north of the main
complex (B and C), while a compact region (D)
lies to its southwest.
All six reconstructions in Appendix~\ref{sec:robustness}
recover A, the B+C complex, and D, although C is not
always a distinct peak.
A, the B+C complex, and D correspond to the
multiple-image systems 2, 1, and 3, respectively,
identified by \citet{Furtak2026}.
Our lens model also predicts counterimages
of A and the B+C complex near D21 and D22,
respectively, where the BCG dominates the
observed light (Figure~\ref{fig:letter-source}b).

Our fiducial reconstruction reveals two peaks,
B and C, separated by 1.97~kpc within a common
envelope. The inferred separation ranges from
1.52 to 2.11~kpc across the four lens models
tested (Appendix~\ref{sec:geometry}).
We take B, the brightest peak, as the origin
of the source-plane coordinates.
A secondary peak near A, labeled A$^\prime$,
appears in all five reconstructed bands
(Figure~\ref{fig:letter-source}d), although its
prominence depends on the source prior.
To illustrate the gain in spatial resolution
provided by strong lensing, we simulate a Roman
observation of the \emph{unlensed} source
(Figure~\ref{fig:letter-source}f).
Even without added noise, B and C blend into
a single peak in F146, and A$^\prime$ is no
longer distinguishable from A.
Strong lensing thus reveals substructure that
would otherwise remain unresolved by Roman.

\begin{figure*}[!tp]
\centering
\includegraphics[width=.97\textwidth]{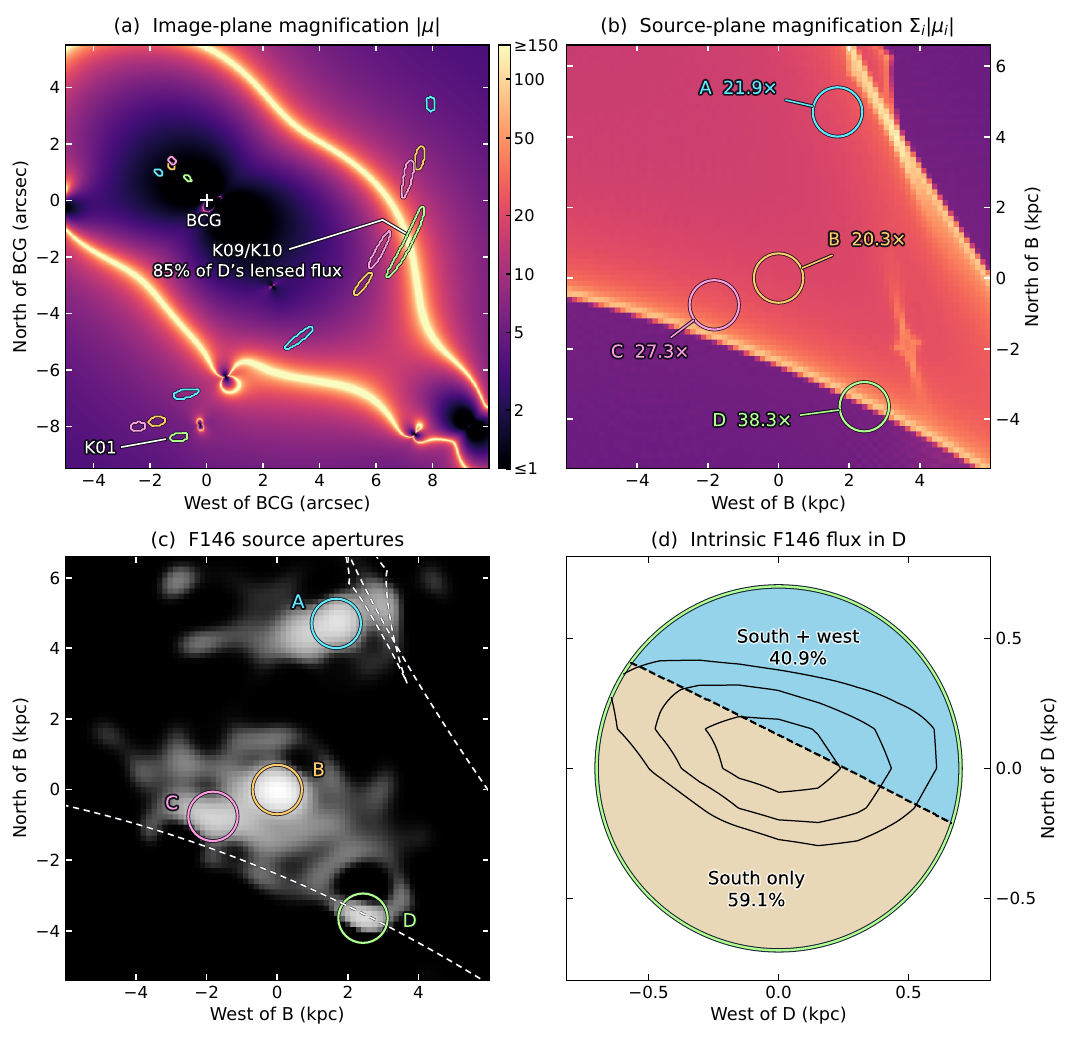}
\caption{(a) Image-plane magnification $|\mu|$. Colored outlines trace the predicted images of the apertures in (c).
(b) Source-plane magnification. We sum $|\mu|$ over all images of each source position in the cutout, then average over each source basis function.
Both maps use the same logarithmic scale.
The labels in (b) give the ratio of total lensed to intrinsic F146 flux for each aperture.
(c) Reconstructed F146 source with circular apertures of radius 0.70 proper kpc.
Dashed curves in (c,d) trace the caustic.
(d) The southern image near K01 covers the entire D aperture (green circle).
The western images near K09 and K10 trace the same patch (blue).
Counted once, this patch covers 39.7\% of the aperture area and supplies 40.9\% of its intrinsic F146 light.
The pair accounts for 85\% of D's predicted lensed F146 flux.
These fractions depend on the lens model and include light outside the X-shooter slit.
Solid black contours mark 35, 60, and 85\% of the peak F146 surface brightness in D.}
\label{fig:letter-coverage}
\end{figure*}

Region D lies 4.38~kpc southwest of B in projection
in our fiducial reconstruction.
To compare the four regions on the same physical
scale, we center circular apertures of radius
0.70 proper kpc on the F146 peaks A--D
(Figure~\ref{fig:letter-coverage}c).
The radius enclosing half the reconstructed F146
light in the D aperture is 0.33~kpc, and ranges from
0.32 to 0.44~kpc across the six reconstructions (Appendix~\ref{sec:robustness}).
K09 and K10 in the blue arc have the bluest
$\mathrm{F062}-\mathrm{F158}$ colors of the 13 knots.
Our model places them in opposite-parity images
of the same part of D.
The much fainter knot K01 lies in a third image
of D in the southern arc
(Figure~\ref{fig:letter-coverage}a).

A fold caustic crosses the D aperture
(Figure~\ref{fig:letter-coverage}d).
Source points just inside the caustic produce
two more images than those just outside
\citep[e.g.,][]{Schechter2025}.
The faint southern image near K01 covers the
entire aperture, while the two additional images
in the west trace the same portion of D inside
the caustic.
This portion covers 39.7\% of the aperture area
and contributes 40.9\% of its intrinsic F146 light,
yet the western pair accounts for 85\% of the
predicted lensed F146 flux from the aperture
(Figure~\ref{fig:letter-coverage}a,d).
Differential magnification also nearly doubles
the F146 flux ratio of D to B, from 0.295 in
the source plane to 0.56 when we sum over all
predicted images of each region
(Figure~\ref{fig:letter-coverage}b).

In the Roman images, K09 and K10 together are
0.45~mag bluer than K01 in $\mathrm{F062}-\mathrm{F158}$.
This color difference persists for all choices
of local background tested
(Appendix~\ref{sec:sed-method}).
However, the three photometric apertures weight
different parts of D.
To test whether the region producing the blue
arc is intrinsically bluer than its surroundings,
we compare the portion of D imaged twice in the
west (blue in Figure~\ref{fig:letter-coverage}d)
with the rest of the D aperture in the
reconstructed source.
The resulting color difference is
$-0.07\pm0.22$~mag, consistent with zero.

\subsection{Stellar Populations and Star Formation}
\label{sec:populations}
The unusually blue colors of K09 and K10 raise
the question of whether D is forming stars more
rapidly per unit stellar mass than the other
regions of \target.
The combination of gravitational magnification
and Roman's high-resolution multiband imaging
allows us to compare the stellar populations
of these regions on sub-kiloparsec scales.

In each of the five bands, we integrate the reconstructed
surface brightness over the apertures defined in
Figure~\ref{fig:letter-coverage}c.
We fit the resulting five-band photometry
at fixed $z_{\rm s}=1.4547$ using Prospector v1.4.1
\citep{Johnson2021} and templates generated
with the Flexible Stellar Population Synthesis
code \citep[FSPS;][]{Conroy2009,Conroy2010}.
In our fiducial fits, we assign equal prior
probabilities to constant and delayed exponential
star formation histories (SFHs), which we
collectively refer to as smooth SFHs.
In the delayed exponential model, the star formation
rate (SFR) follows
$\mathrm{SFR}(t)\propto t\,e^{-t/\tau}$,
where $t$ is the time since star formation began.
We adopt log-uniform priors on the duration
of star formation (25~Myr to 4.34~Gyr) and,
for delayed exponential histories, on
$\tau$ (30~Myr to 3~Gyr).

\begin{figure*}[t]
\centering
\includegraphics[width=\textwidth]{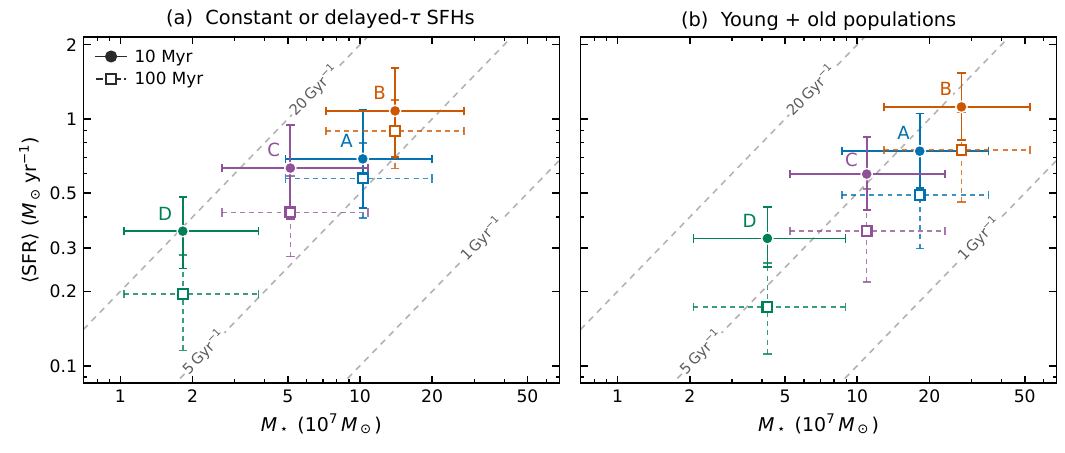}
\caption{Stellar mass and recent star formation in the four
source-plane apertures. We fit the five Roman fluxes in each
aperture with Prospector at fixed lens geometry.
Panel (a) assumes a constant or delayed exponential star
formation history. Panel (b) combines a young population
forming stars at a constant rate with an older, single-age
population. Filled circles and open squares show the mean
SFR over the past 10 and 100~Myr, respectively. We divide the mass
formed in each interval by its full duration, even if star
formation began more recently.
Symbols and error bars show posterior medians and
16th--84th percentiles. Gray diagonal lines mark constant
specific SFRs of 1, 5, and 20~$\mathrm{Gyr}^{-1}$.}
\label{fig:letter-populations}
\end{figure*}

Region D stands out for its high specific star
formation rate (Figure~\ref{fig:letter-populations}).
In our fiducial fits, its median stellar mass is
only 13\% of that in B, yet its median SFR over the
past 10~Myr is 33\% of that in B.
For D we infer a mass in living stars of
$1.82^{+1.95}_{-0.79}\times10^7\,M_\odot$ and a 10~Myr SFR of
$0.35^{+0.13}_{-0.10}\,M_\odot\,\mathrm{yr}^{-1}$. We quote
medians and 16th--84th percentiles at fixed lens geometry
(Appendix~\ref{sec:sed-method}).
D has the highest median specific star formation rate
($\mathrm{sSFR}_{10}=\mathrm{SFR}_{10}/M_\star$) of the four
regions, although its 68\% interval overlaps that of B.

Young stars can dominate the light even when
older stars contribute much of the stellar mass.
To test how this affects our estimates, we refit
all four regions with Prospector using a young
component forming stars at a constant rate for
25--200~Myr and a single-age population
0.5--4.34~Gyr old.
Across A--D, the median stellar masses increase
by factors of 1.8--2.3, while the median
$\mathrm{SFR}_{10}$ values change by less than
8\% (Figure~\ref{fig:letter-populations}).
For D, the median mass rises to
$4.22\times10^7\,M_\odot$ and the median
$\mathrm{sSFR}_{10}$ falls from 20.6 to
$8.1~\mathrm{Gyr}^{-1}$, still the highest
of the four regions.
We repeat the comparison for all four regions using templates
from CIGALE \citep{Boquien2019,Burgarella2025} and
BAGPIPES \citep{Carnall2018}.
For both smooth and two-component SFHs, all
three codes give D the lowest median stellar
mass and the highest median $\mathrm{sSFR}_{10}$
(Appendix~\ref{sec:sed-method}).


\subsection{Gas Kinematics in the Western Arcs}
\label{sec:western}

\begin{figure*}[tp]
\centering
\includegraphics[width=.91\textwidth]{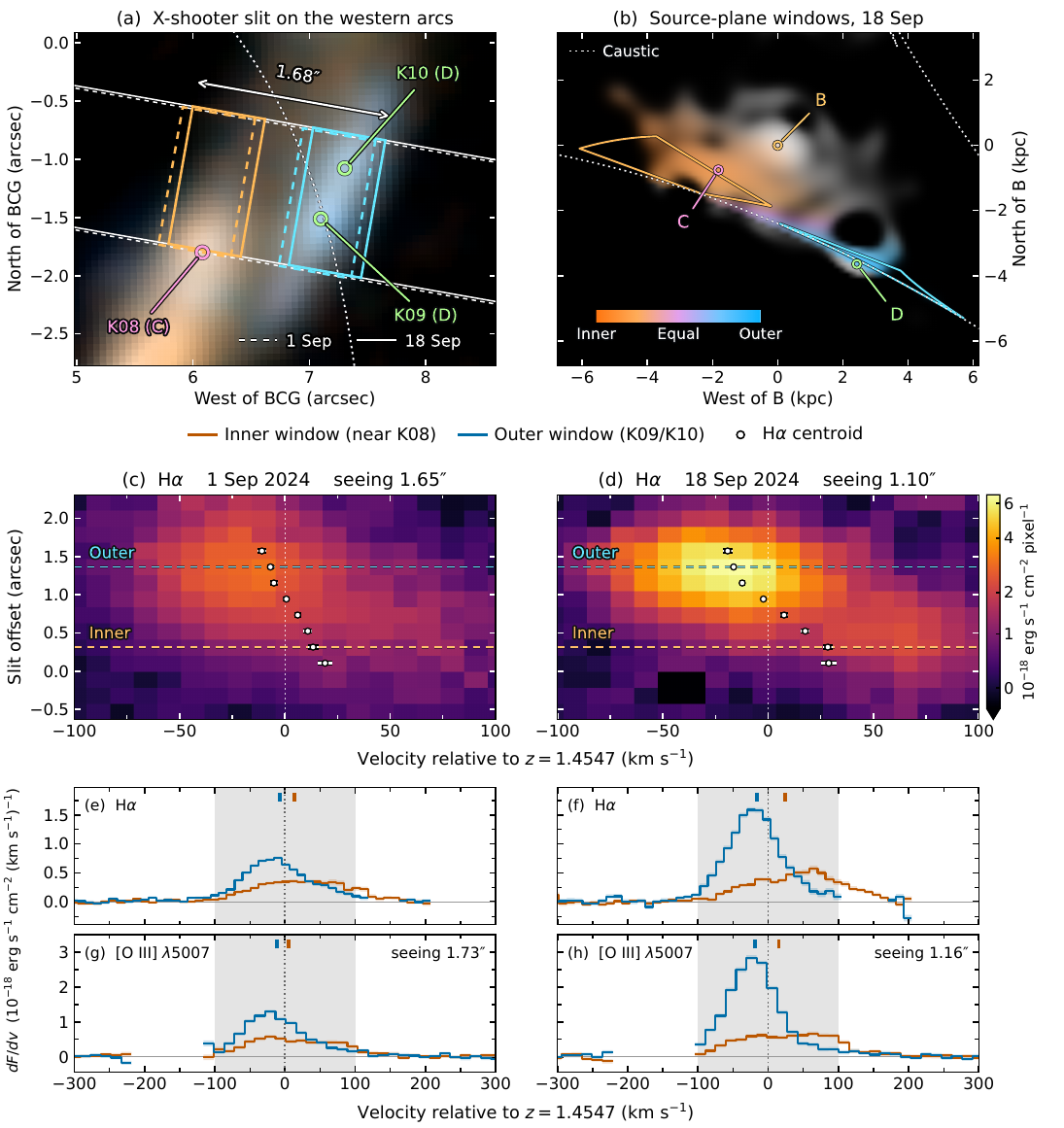}
\caption{
(a) X-shooter slit and extraction windows on September~1 (dashed)
and 18 (solid) over the five-band Roman image from
Figure~\ref{fig:letter-source}c. The \asec{1.68} span includes
the gap between the inner window near K08 (C) and the outer
window containing K09 and K10 (D).
(b) September~18 extraction windows (outlines)
mapped onto the reconstructed F146 source (grayscale).
Colors show the relative contributions of each
source pixel to the inner (orange) and outer (blue)
windows after accounting for seeing near \ha.
The dotted curves in (a) and (b) trace the tangential
critical curve and its caustic, respectively.
(c,d) Continuum-subtracted \ha\ spectra along the slit
with a common asinh stretch. Slit offsets increase outward
from the edge of the inner window nearest the BCG.
Horizontal dashed lines mark the centers of the extraction
windows. White points and horizontal error bars show the
flux-weighted \ha\ centroids and their statistical uncertainties
in the eight \asec{0.21} rows spanning both windows and the
intervening gap.
(e--h) Continuum-subtracted \ha\ and \oiii\ flux densities per
unit velocity in the inner (orange) and outer (blue) windows.
Shaded bands show statistical uncertainties, gaps mark masked
bins, and short vertical bars mark the line centroids.
The gray interval ($\pm100$~\kms) is the velocity range shown
in (c,d) and used for all centroid measurements.
Velocities are relative to $z=1.4547$.}
\label{fig:letter-spectra}
\end{figure*}

The X-shooter slit crosses two adjacent arc segments
west of the BCG (Figure~\ref{fig:letter-spectra}a).
In our lens model, K08 maps to C, while K09 and K10
map to the same part of D.
On both nights of observations, the \ha\ centroid shifts progressively
blueward along the slit toward the pair
(Figure~\ref{fig:letter-spectra}c,d).
The centroid differences between the outer window
containing the pair and the inner window near K08
(outer minus inner) are $-21.4\pm2.5$ and
$-39.8\pm2.1$~\kms\ in \ha,
respectively, and $-16.5\pm3.9$ and $-33.7\pm2.4$~\kms\
in \oiii\ (Figure~\ref{fig:letter-spectra}e--h).

Both lines show a larger blueshift in the outer
window on September~18, when the seeing was better.
Even then, the seeing FWHM near \ha\ (\asec{1.10})
was comparable to the separation of the window
centers (\asec{1.05}).
In our F146 model, seeing spreads light from the
region between C and D into both windows
(Figure~\ref{fig:letter-spectra}b).
To estimate the underlying velocity difference,
we model the two-dimensional spectra using
our lens model and F146 reconstruction.
A linear velocity field along the C--D axis
yields a line-of-sight velocity difference of
96~\kms, while allowing B, C, and D to have
independent velocities gives 85~\kms.
Both models place the gas near D blueward
of that near C.

Both lines are brighter in the outer window
(Figure~\ref{fig:letter-spectra}e--h).
The outer-to-inner \ha\ flux ratio is $1.43\pm0.07$
on September~1 and $1.95\pm0.08$ on September~18, consistent with the higher (specific) star formation of component D, or alternatively a lower dust attenuation.
Using the reconstructed F146 light inside and
outside the D aperture as separate spatial templates,
we estimate that D contributes most of the
outer-window \ha\ emission on both nights
(Appendix~\ref{sec:line-method}).

\section{Discussion and conclusions}
\label{sec:discussion}

This is the first pixelated reconstruction
of a strongly lensed source from multiband Roman imaging, showcasing its capability.
From the F146 arcs, we jointly infer the mass distribution
in the core of \cluster\ and the surface brightness of
\target\ at $z=1.4547$. Holding the lens model fixed, we
reconstruct the source independently in all five bands.
Our fiducial reconstruction reveals two peaks (B and C)
in the main complex, an elongated feature (A) to the north,
and a compact star-forming region (D) to the southwest.
Although nearly 2~kpc apart, B and C blend together in
our simulated Roman image of the unlensed source.
The two knots in the blue arc are mirror
images of the same star-forming site within D.

D has the lowest median stellar mass and the highest median
$\mathrm{sSFR}_{10}$ of the four regions, although the
68\% intervals for $\mathrm{sSFR}_{10}$ overlap for B and D.
Allowing for an older stellar population in the Prospector
fits more than doubles the median mass inferred for D
while leaving its recent SFR nearly unchanged. D could be
a star-forming clump within a larger galaxy or a low-mass
companion.

The archival VLT/X-shooter spectra reveal a velocity gradient along the slit on both nights. The \ha\
centroid shifts progressively blueward toward the pair,
where the \ha\ emission is stronger. The \oiii\ centroid
shifts in the same direction between the two windows.
\citet{Jullo2026} suggested that the asymmetric \ha\
profile might indicate an outflow. Given the observed
gradient, blending emission from different positions
along the slit could also contribute to the asymmetry.

Even a slit covering both western images in full would
miss the part of D on the other side of the fold caustic.
In our fiducial model, the pair accounts for 85\% of the predicted
lensed F146 flux from the D aperture, yet the region imaged twice
supplies only 41\% of its intrinsic F146 light. Spatially resolved
spectroscopy of the fainter southern image, which spans
the entire aperture, could reveal how much of D's \ha\
emission the western spectra miss.

In a single commissioning field, Roman imaged Abell~3128
and resolved individual knots in the arcs around the more
distant cluster \cluster.
With its combination of wide sky coverage and high-resolution
multiband imaging, Roman will uncover large samples of strong
lenses ranging from individual galaxies to massive clusters
\citep{Wedig2025,Furtak2026}.
For the most highly magnified sources, pixelated reconstructions
could reveal how galaxies assemble their stellar mass on
sub-kiloparsec scales across cosmic time.
Such a sample would allow us to investigate how the sizes
and stellar masses of star-forming regions evolve with
redshift and whether compact regions like D contributed
a larger fraction of their hosts' star formation at
earlier epochs.

\begin{acknowledgments}
We congratulate the Roman teams at NASA, STScI,
and IPAC on the release of the mission's first images.
We are deeply grateful to the scientists, engineers, and
operations staff whose years of work gave us this remarkable
view of a galaxy far beyond Abell~3128.
H.Q.\ thanks Wolfgang Enzi, Lana Eid, Simon Birrer, Liliya L.~R.~Williams, and Giovanni Granata for helpful discussions.
The authors used ChatGPT and Codex (OpenAI) to assist with writing
and editing the manuscript, checking references, and
preparing the plotting scripts.
\end{acknowledgments}

\section*{Data availability}

We retrieved the Abell~3128 images from the Mikulski Archive
for Space Telescopes at the Space Telescope Science Institute
(STScI). NASA's Nancy Grace Roman Space Telescope
obtained these images during commissioning (PID~1061).
NASA's Science Mission Directorate supports Roman.
The Association of Universities for Research in Astronomy,
Inc., operates STScI under NASA contract NAS5-26555 for
Roman.
The Level 2 exposures covering the sources of interest can be accessed via
\dataset[doi:10.17909/tyz8-he67]{https://doi.org/10.17909/tyz8-he67}. 
The Level 3 mosaics used in this work are publicly available at MAST, but they are
not yet available through the MAST DOI Portal.
The VLT/X-shooter spectra are available from the ESO Science
Archive (programme 113.26QD.001).

\restartappendixnumbering
\appendix
\section{Source Morphology and Spatial Resolution}
\label{sec:robustness}

\begin{figure}[!ht]
\centering
\includegraphics[width=.90\textwidth]{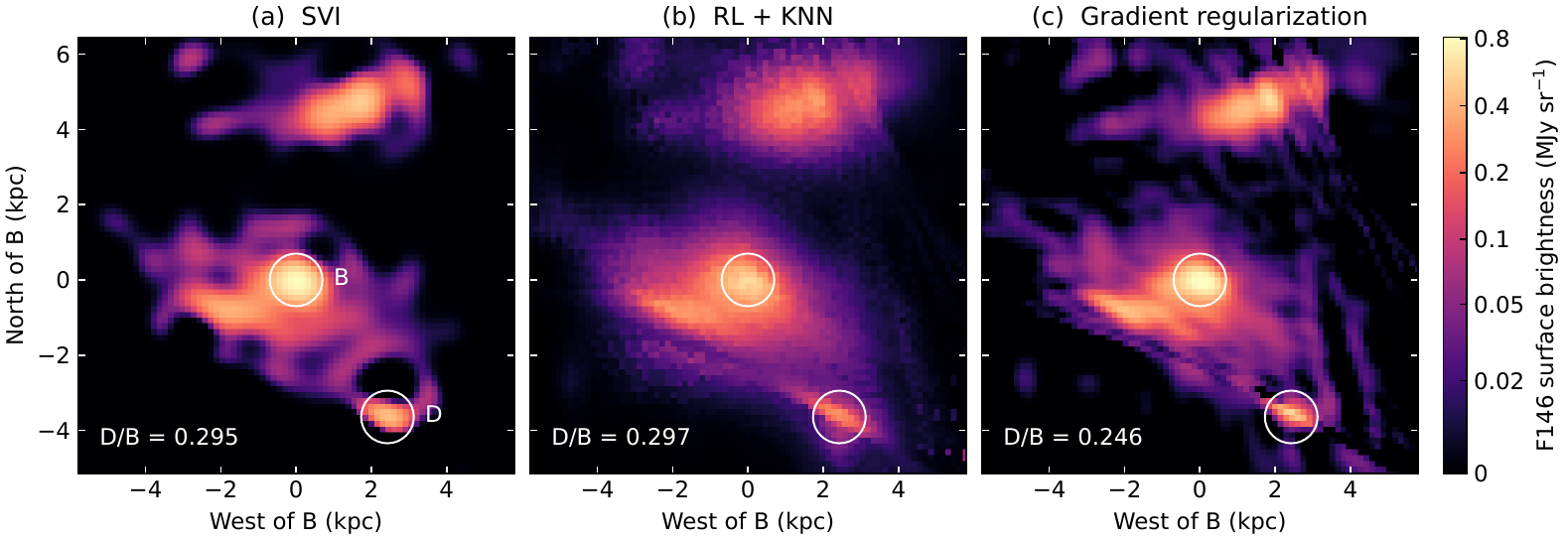}
\caption{F146 reconstructions with the fiducial lens and a common
asinh stretch. White circles mark the 0.70~kpc apertures around
B and D. Coordinates are relative to peak B in (a).}
\label{fig:inversions}
\end{figure}

We compare three F146 reconstructions for each of two fixed lenses,
our fiducial model and the public deflections in Appendix~\ref{sec:geometry}.
Figure~\ref{fig:inversions} shows (a) SVI, (b) three Richardson--Lucy
iterations followed by averaging the six nearest back-projected
samples \citep[RL + KNN, following][]{Eid2026}, and (c) a nonnegative
inversion penalizing squared differences between adjacent source pixels.
We select the penalty strength using withheld image blocks.

All six reconstructions recover A, the B+C complex, and D.
Holding the apertures fixed for each lens, we find intrinsic F146
flux ratios D/B of 0.25--0.30 for the fiducial lens and 0.37--0.40
for the public deflections. With the fiducial lens, SVI separates
B and C for kernel widths of \asec{0.035}, \asec{0.0525}, and
\asec{0.070}. Strong gradient regularization merges them with either lens.

To test what sizes we can recover, we replaced D with circular
20~nJy sources at one position in the D aperture, 285~pc inside the
fold caustic. We used the fiducial lens, F146 PSF, and a common noise realization.
For input half-light radii of 50, 100, and 150~pc, SVI recovered
276, 279, and 287~pc within 0.70~kpc of the input center.
Two 10~nJy sources with 40~pc half-light radii yielded a single peak
at 150~pc separation both parallel and perpendicular to the local
caustic, and at 300~pc perpendicular to it. The 0.33~kpc radius in
Section~\ref{sec:magnification} measures the concentration of
reconstructed light in the D aperture. An individual clump could
be more compact.

\section{Sensitivity to the Lens Model}
\label{sec:geometry}

For the NFW halo, we adopt Gaussian priors on
$\ln[M_{200}/(10^{15}M_\odot)]$ and $\ln c$ with means
$\ln 0.98$ and $\ln 3.1$ and dispersions 0.38 and 0.31, respectively.
For the 119 luminosity-scaled galaxies, we retain the observed shapes
and set $\log_{10}s_i=-0.2(M_{{\rm F158},i}+22)$. The dPIE strength,
core radius, and truncation radius are $A_{\rm gal}\,\asec{0.35075}s_i$,
$0.2s_i$~kpc, and $6s_i$~kpc, with a free common amplitude $A_{\rm gal}$.
D02, D03, D04, D12, and K04 have circular, zero-core dPIE profiles
with independent strengths. We fit the truncation radii of D03 and
K04 and fix the others at \asec{3}. In ten paired fits retaining
the light of K04, adding mass there consistently reduced the residual
rms within \asec{0.25} of K04. This improvement alone cannot
establish cluster membership.

We initialized the fiducial lens with an approximation to the
\href{https://doi.org/10.5281/zenodo.25246156}{public v1.0 deflections}
of \citet{Furtak2026} and varied the mass parameters in the F146 fit.
For comparison, we fixed the published deflections after scaling them
to $z_{\rm s}=1.4547$ and rotating them to sky coordinates.
We also tested a second NFW initialization and a cored isothermal halo.
For each lens we refit all five source maps and the K04 light.
Summing all predicted images of the D aperture in the cutout before
masking and PSF convolution and dividing by its intrinsic flux gives
F146 magnifications of 34.1--39.5 across these four models.

Across the four lens models, the western pair
accounts for 85--86\% of the predicted lensed
F146 flux from the D aperture, while the portion
imaged twice in the west contributes 38--42\%
of its intrinsic F146 light.
D retains the lowest median stellar mass and
highest median $\mathrm{sSFR}_{10}$ of A--D
in both sets of Prospector fits.

These comparisons do not capture the full
uncertainty in absolute source sizes and
magnifications. With all arcs placed at a
single source redshift, the mass-sheet
degeneracy remains unresolved
\citep{Falco1985,Schneider2013}.

\section{Photometric and Spectroscopic Measurements}
\label{sec:measurements}

\subsection{Aperture photometry and stellar populations}
\label{sec:sed-method}

We subtract the local background and measure knot colors in apertures
of radius \asec{0.23} after matching the PSFs to a FWHM of \asec{0.270}.
Blank apertures give the statistical errors. Across the background
annuli tested, K01 remains 0.31--0.48~mag redder than the western pair
in $\mathrm{F062}-\mathrm{F158}$. In the reference apertures, the
fiducial model overpredicts the F146 flux of K01 by 39\% and
underpredicts those of K09 and K10 by 23\% and 20\%, respectively.

For source-plane photometry, we linearize the aperture fluxes in the
SVI coefficients, rescale their errors using off-arc scatter, and add
15, 10, 8, 8, and 10\% in quadrature for F062, F106, F146, F158, and F213.
These errors exclude lens, foreground, and image identification
uncertainties. We retain the weak F213 measurement of D
($42.9\pm23.8$~nJy), which the positivity prior may bias upward.

For all three template libraries we assume independent Gaussian
errors across bands and a log-uniform prior on total mass formed
($10^4$--$10^{12}\,M_\odot$). We report mass in living stars.

Our Prospector models include MIST tracks, C3K spectra, nebular lines
and continuum, Galactic reddening \citep[$E(B-V)=0.0138$,][]{Cardelli1989},
and Calzetti attenuation \citep{Calzetti2000}. We adopt uniform priors
on $A_V$ (0--2~mag) and $\log U$ ($-3.8$ to $-1.3$) and a log-uniform
prior on the shared stellar and gas metallicity ($0.05$--$1.5\,Z_\odot$).
Ages, durations, and $\tau$ have log-uniform priors over the ranges in
Section~\ref{sec:populations}. A prior uniform in linear time raises D's
median mass for smooth SFHs from $1.82\times10^7$ to $3.76\times10^7\,M_\odot$.
In the two-component fits, both populations share metallicity and
attenuation. The young component's fraction of the mass formed has
a log-uniform prior from 0.001 to 0.99.

BAGPIPES and CIGALE use the models of \citet{BruzualCharlot2003}
and allow smooth histories as short as 10~Myr. BAGPIPES uses updated
models with MILES spectra, a Kroupa-family IMF, and the Prospector
dust, metallicity, and ionization priors. Its two-component models
combine 5--200~Myr of constant star formation with a 0.5--4.34~Gyr
single-age population. CIGALE adopts the IMF of \citet{Chabrier2003},
$Z=0.004$, 0.008, or 0.020, and the same $\log U$ range. Stellar and
nebular attenuation follow the Calzetti and Cardelli laws, respectively,
with shared $E(B-V)=0$--0.48~mag. CIGALE combines an older exponential
component (age 1--4~Gyr, $\tau=100$ or 300~Myr) with 10--158~Myr of
nearly constant star formation contributing 1--80\% of the mass formed.

\subsection{X-shooter line measurements}
\label{sec:line-method}

We use barycentrically corrected vacuum wavelengths and subtract the
median continuum 1150--1850~\kms\ on either side of each line in each
row. We measure flux-weighted centroids within $\pm100$~\kms\ of
$z=1.4547$ in both windows and, for \ha, in the eight rows in
Figure~\ref{fig:letter-spectra}c,d. For integrated fluxes, we sum
two Gaussians fitted within $\pm205$~\kms\ with velocities and widths
shared across rows and lines per visit. Amplitudes vary by row and
line. We repeat the measurements for 1200 realizations per visit,
resampling line-free residuals in blocks of five spectral pixels
spanning all eight rows. Errors are half the central 68\% interval.

To estimate D's contribution to the integrated \ha\ flux,
we calculate how much of the F146 light from inside and outside
the D aperture enters each window after lensing and seeing.
For each night, the two measured window fluxes determine one
\ha-to-F146 ratio for D and one for the rest of the source.
We attribute 73\% and 83\% of the outer-window \ha\ flux to D
on September~1 and 18, respectively. The two windows alone
cannot test how closely \ha\ follows F146 within either region.

\bibliography{references}
\bibliographystyle{aasjournalv7}
\end{document}